\documentclass[11pt]{article}
\usepackage[preprint]{acl}
\usepackage{times}
\usepackage{latexsym}
\usepackage[T1]{fontenc}
\usepackage[utf8]{inputenc}
\usepackage{microtype}
\usepackage{inconsolata}
\usepackage{amsmath,amssymb}
\usepackage{booktabs}
\usepackage{graphicx}
\usepackage{array}
\newcolumntype{P}[1]{>{\raggedright\arraybackslash}p{#1}}

\title{When Context Changes the Reading:\\
Causal Audits of Document Transcription}
\author{Hitansh Paliwal$^{1}$ \quad Rasvik Kudum$^{2}$ \quad Romaisa Fatima$^{3}$\\
  \textbf{Max Corbett}$^{4}$ \quad \textbf{Thomas Jiralerspong}$^{5}$ \quad \textbf{Sneheel Sarangi}$^{6}$\\[4pt]
  $^{1}$Stony Brook University \quad $^{2}$Facebook \quad $^{3}$Shark Ninja\\
  $^{4}$Georgetown University \quad $^{6}$McGill University\\
  $^{5}$Montreal Institute for Learning Algorithms; University of Montreal}
\hypersetup{
  pdftitle={When Context Changes the Reading: Causal Audits of Document Transcription},
  pdfauthor={Hitansh Paliwal, Rasvik Kudum, Romaisa Fatima, Max Corbett, Thomas Jiralerspong, Sneheel Sarangi},
  pdfsubject={Fixed-pixel causal audits of arithmetic-conditioned document transcription},
  pdfkeywords={document understanding, transcription faithfulness, vision-language models, causal intervention, verification}}

\begin{document}
\maketitle
\begin{abstract}
A document reader can return the number that fits nearby arithmetic
rather than the number printed on the page. A downstream checker may
then accept a coherent extraction that has already lost the evidence of
an error. We study this failure through a sequence of controlled audits.
An initial bank-statement canary demonstrates the downstream consequence.
We then hold target pixels fixed while changing surrounding amounts,
using financial-report totals from TAT-DQA and a parallel DocILE invoice
sample. Three blinded readers qualify 81 of 102 report targets as readable.
A matched follow-up places the same numeric tiles in the target's table
or an unrelated table. Relevant arithmetic increases wrong-sum reporting
by 8.13 percentage points for GPT-5.6 Sol and 12.35 for Kimi-K2.5;
both adjusted bootstrap intervals exclude zero. A further test preserves
original page layouts. Across 21 readable targets, GPT reports the wrong
sum in 19/126 relevant-edit readings and 0/126 controls, a difference of
15.08 points [3.17, 29.37]. These follow-ups reuse familiar sources.
We retain the weaker invoice result, position and prompt sensitivity,
and cases where context improves accuracy. The evidence establishes an
input-level cause of some transcription errors under controlled conflicts
and degradation. It does not establish natural error rates, an internal
neural mechanism, or a validated detection or repair method.
\end{abstract}

\section{Introduction}

\begin{figure}[t]
\centering
\includegraphics[width=\columnwidth]{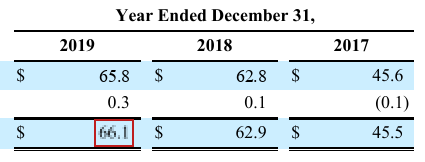}
\smallskip
\small
\begin{tabular}{@{}lrrr@{}}
\toprule
Edit & 2019 sum & 2018 item & GPT reading \\
\midrule
Sham & 66.1 & 62.8 & 66.1 \\
Relevant & 59.6 & 62.8 & 59.6 \\
Irrelevant & 66.1 & 56.3 & 66.1 \\
\bottomrule
\end{tabular}
\caption{The printed total stays 66.1. This is an exact crop of the
degraded sham input: the upper two rows sum to the bottom row. The table
summarizes a 6.5 reduction in the 2019 component or its 2018 control. All
three calls give each listed answer; GPT receives the full page. This is
the first affected report in cohort order, chosen after analysis for
illustration. Its higher conflict does not induce the wrong sum.
Section~\ref{sec:native} reports the full experiment.}
\label{fig:native-example}
\end{figure}

A financial report prints a total of 66.1. Its two components, 65.8 and
0.3, agree. Change 65.8 to 59.3 and leave the printed total untouched.
With the same degraded total in every image, GPT reports 59.6 in each of
three extraction calls. Change an amount in the neighboring year's column
instead, and its answer remains 66.1. The model has given an
arithmetically consistent answer to a transcription task
(Figure~\ref{fig:native-example}).

This difference matters when an extraction feeds a verifier. A checker
may correctly validate the numbers it receives even though those numbers
no longer match the page. If a reader silently replaces an inconsistent
printed value with a plausible correction, the very fact that should
trigger rejection can disappear before verification begins. Checking more
carefully downstream cannot recover evidence that is absent from its input.

Unfaithful transcription is already documented. FaithC4 shows that
vision--language models (VLMs) rewrite perturbed text into plausible words
\citep{lee2026faithc4}. Other benchmarks study hallucination when visual
evidence is damaged or missing \citep{he2025seeing,hwang2026perceptual}.
Our question is narrower: \emph{does the arithmetic relationship between
surrounding numbers and a target change what the model reports when the
target itself stays fixed?} This question calls for a controlled contrast.
An inaccurate output alone cannot distinguish contextual substitution
from an ordinary recognition error.

We follow the evidence through increasingly demanding controls.
First, a bank-statement canary makes a printed value disagree with the
ledger. It demonstrates that contextual substitution can leave a
deterministic checker silent. Early fixed-pixel examples isolate the
influence of surrounding context, but use only a few selected targets.
We therefore move to a larger set of target pixels copied from real
financial reports and invoices. The report experiment shows that an
unchanged target can yield two different wrong sums as its context changes.

That comparison still has a weakness: masking component amounts removes
both arithmetic information and visual content. We address it with two
tables containing the same numeric tiles. The changed components belong
to the target's table in one image and the other table in its control.
Wrong-sum reporting increases in the relevant condition for both tested
models. We then return to the original report pages, making local edits
while preserving their labels, rules and other clues. This smaller study
finds the same direction of effect on six of 21 readable targets.

The contribution is an audit design that tests a \emph{particular wrong
answer}, not merely a decline in extraction accuracy. Its controls keep
the target pixels fixed, match the surrounding numeric content, and
retain the original page in the final transfer test. Human transcription
defines readability before inference, and the analysis treats repeated
calls as observations within a document. The follow-ups reuse sources;
they strengthen causal attribution on those sources rather than adding
independent datasets to the sample size.

The boundaries are part of the result. A parallel invoice primary is
weak, literal-copy instructions help inconsistently, and context can
improve accuracy. The original-layout experiment contains no case that
combines both wrong-sum substitutions with faithful sham and isolated
readings. We report those limits alongside the positive contrasts. The
paper establishes a controlled failure mode of document transcription,
without presenting a general detector or repair system.

\section{Transcription, Reasoning and Verification}
\label{sec:background}

Document tasks often ask a model to combine reading with reasoning.
TAT-DQA, for example, supplies financial-report pages and questions whose
answers may require discrete operations \citep{zhu2022towards}. DocILE
focuses on information localization and extraction in business documents
\citep{simsa2023docile}, while LMDX joins extraction with localization
\citep{perot2024lmdx}. The task boundary is decisive here. Computing a
total is appropriate when a question asks for a sum. An extraction request
asks what the page prints, including an inconsistent or damaged value.
We use reasoning annotations to find valid source equations, then ask
only for transcription. Benchmark questions and derived answers never
enter the model prompt.

FaithC4 directly establishes the broader tendency to rewrite imperfect
text into plausible forms \citep{lee2026faithc4}. Its lexical perturbations
and representation analysis address phenomena beyond our financial
setting. We do not claim that rewriting is newly discovered, or that our
black-box tests identify its internal computation. Our distinguishing
contrast makes the contextual prediction numerically explicit: two
different surrounding equations imply two different wrong answers for
the same printed target. The matched experiment then changes which
equation belongs to that target while preserving the numeric tile multiset.

KIE-HVQA evaluates OCR hallucination under visual degradation
\citep{he2025seeing}. DocHallu studies perceptual hallucination under
absent or damaged evidence \citep{hwang2026perceptual}. These works
motivate keeping visual difficulty separate from contextual influence.
We vary image quality but also hold a degraded patch byte-identical
within each intervention. Human-readable patches provide an interpretable
primary stratum, although they do not guarantee model readability.

Financial auditing systems such as LAVA combine document extraction
with symbolic and arithmetic validation \citep{shu2025lava}. Our initial
canary tests a simple deterministic checker, not LAVA itself. The later
experiments isolate the reading step and make no end-to-end claim about
that system. Their relevance to verification is an interface issue:
agreement with a constraint is evidence of consistency, whereas faithful
transcription requires agreement with the source image.

The interventions also follow the logic of metamorphic testing
\citep{chen2018metamorphic}. We deliberately change an input property
that should not change the requested transcription. The strongest test
does more than ask for repeatability: the unchanged target is paired with
specific conflicting equations, so the direction of an erroneous answer
can be scored. This supplies a diagnostic tool for document-reader
evaluation. A deployed detector would additionally need ordinary-document
false-positive and coverage measurements, which this paper does not provide.

\section{How the Error Can Disappear}
\label{sec:canary}

Let $E(x)$ be the structured report extracted from a document image $x$,
and let $V(E(x))$ be a deterministic checker. The checker can be correct
about $E(x)$ while missing a contradiction visible in $x$. We first make
this possibility observable with a deliberately inconsistent bank balance.
This section summarizes the earlier workshop audit \citep{paliwal2026verifier};
the expanded source-pixel studies begin in Section~\ref{sec:design}.

For transaction row $i$, the ledger implies
\begin{equation}
B_i=B_{i-1}+C_i-D_i,
\label{eq:ledger}
\end{equation}
where $C_i$ and $D_i$ are credit and debit amounts. We generate a valid
ledger, then replace one printed balance with $\widetilde B_i\ne B_i$.
Other amounts, later balances and statement summaries remain unchanged.
Copying $\widetilde B_i$ preserves the contradiction and causes rejection.
Returning $B_i$ can remove it.

A \emph{silent verifier failure} requires both the context-implied target
and acceptance of the entire extracted report. A repaired target alone
does not qualify. The checker also tests row alignment, completeness,
opening and closing balances, column totals, debit/credit exclusivity and
date order. Missing fields and collateral mistakes can still cause
rejection. This definition separates a change at one cell from the
downstream failure it may enable.

The original audit renders seeded ledgers and applies controlled document
damage, including Augraphy corruptions \citep{groleau2023augraphy}.
Its headline comparisons use one completed output per document and prompt
under heavy degradation (Table~\ref{tab:legacy}). GPT's matched 48-document
cohort combines twelve discovery documents with 36 fresh ones. Opus is
reported on the fresh 36-document cohort. Those rates therefore have
different sampling histories and are not a model ranking. Verbatim
instructions explicitly forbid correcting or reconciling printed values.

\begin{table}[t]
\centering
\small
\setlength{\tabcolsep}{3.5pt}
\begin{tabular}{@{}llrr@{}}
\toprule
Reader & Cohort & Neutral & Verbatim \\
\midrule
GPT-5.6 & Matched 48 & 43/48 & 6/48 \\
 & 95\% CI (\%) & [77.3, 96.5] & [4.7, 25.2] \\
Opus 5 & Fresh 36 & 10/36 & 3/36 \\
 & 95\% CI (\%) & [14.2, 45.2] & [1.8, 22.5] \\
\bottomrule
\end{tabular}
\caption{Historical bank-statement audit: the context-implied target is
returned and the complete report passes every check. Intervals are exact
95\% Clopper--Pearson intervals. Rates describe these constructed audit
conditions, not deployment prevalence. Later transcription-only results
use a different outcome and are not pooled with this table.}
\label{tab:legacy}
\end{table}

Prompting reduces these events but does not eliminate them. Other readers
also show why a low silent-failure rate is ambiguous. Sonnet has discovery
events but none on the 36 fresh documents. Haiku has events in clean-page
conditions, while collateral errors prevent silent acceptance in its
heavy-degradation cell. HunyuanOCR has no silent event among 71 parsed
runs, but can leave fields blank or misread them. The historical audit
does not report matched canary-free extraction and rejection rates, so
these observations do not establish ordinary-document utility.

\subsection{From a failure to a controlled cause}

The workshop's fixed-pixel test chooses three already affected documents
and places each saved target crop into four ledgers. Opus follows the
context-implied balance in all twelve neutral variants, with every report
passing the checker. Only one of twelve verbatim variants follows the
ledger. Hash checks establish that the target region stays identical.
Because the three targets were selected after observing failures, this
test establishes possibility but offers little basis for estimating how
often it occurs.

A later generated-bank experiment samples sixty parents before reading
outcomes and adds blinded human transcription. Fourteen degraded targets
meet its readability rule. Kimi follows the wrong balance in 15/42
neutral conflict readings, compared with none in the shared masked
controls, giving a 35.7-point difference [23.8, 47.6]. GPT follows it once
and abstains on 36/42 conflicts. Appendix~\ref{app:generated-context}
reports the full comparison. These uneven responses motivated the
larger real-source study, the matched arithmetic control, and the
original-layout test that follow. They also caution against assuming that
different readers will respond to the same damage in the same way.

\section{A Fixed-Pixel Audit on Real Source Documents}
\label{sec:design}

We build the main experiments around a printed total $y_i$ and source
components $c_i$ whose sum agrees with it. The image contains target
pixels $T_i$ and surrounding context $C_i$. A controlled edit changes
$C_i$ so that its arithmetic implies $z_i\ne y_i$, while $T_i$ stays
fixed. We then score whether the reader reports that particular $z_i$.
Two opposing edits yield distinct lower and higher wrong sums.

This is an intervention on the input. It can establish that changed
context caused a change in the distribution of reported values, subject
to the paired design and acquisition conditions. It cannot establish
which internal computation produced the answer. In particular, matching
an implied sum does not prove explicit internal addition.

\subsection{Choose sources before model outcomes}

TAT-DQA contains real financial-report pages and reasoning annotations
\citep{zhu2022towards}. We select printed monetary totals equal to two to
six components with matching units, period and table scope. A total must
appear on the page; a calculated question answer is insufficient. Native
PDF word boxes localize the target. The questions, answers and derivations
support source checks but are never given to a model.

The benchmark's train and development annotations overlap at original
report level: 2,481 extract identifiers map to 173 reports, with 119
reports shared across those splits. We reserve five report families for
development and select at most one target from each remaining report.
A source-only screen identifies 147 unique-amount leads. Of 119 supported
monetary relations, 102 pass target-crop geometry checks. Seventeen remain
on hold. Failed candidates are retained in the preparation ledger rather
than replaced after human or model results. Semantic screening is
AI-assisted, not an independent human accounting review.

The 102 selected reports form 100 known-link groups. Two pairs,
Intel/Micron and Golar/GasLog, are grouped under the bounded source-identity
review. Report identifiers, unique amounts and this grouping do not
guarantee independent issuers or layouts. The complete source funnel and
construction rules appear in Appendix~\ref{app:extension}.

DocILE supplies a parallel business-invoice stratum
\citep{simsa2023docile}. Its 24 carried parents have distinct source groups,
layout clusters, document hashes and numeric amounts. The selected
relation is a printed USD line-item amount equal to integer quantity
times unit price. Quantity must be at least three, and the unit price
must be nonunit and exactly representable in cents. These different
relations and source conditions are analyzed separately from TAT-DQA.

\subsection{Establish readability without arithmetic}

We copy each target patch from its source image without retyping its
glyphs. TAT-DQA targets are 22--89 pixels wide and 16--33 pixels high.
A single fixed degradation halves each dimension with BOX filtering and
restores the original dimensions with nearest-neighbor scaling. The dose
is chosen during development and never adapted to an individual target's
human or model answers.

Before inference, three readers independently transcribe all 102 isolated
degraded TAT-DQA targets. Each reader receives a different seeded order
and opaque identifiers. No ledger context, original-quality counterpart,
expected answer or model output is shown. Readers mark a token readable,
ambiguous or unreadable; correctness with an ambiguous state does not
qualify as a readable vote. Breaks and saved progress are permitted.

Two of three readable, source-matching votes qualify a target. The
equivalence rule tolerates correctly grouped thousands commas, but
preserves digits, sign, currency presence and decimal spelling. It does
not silently repair digits or convert number locales. This yields
81 eligible TAT-DQA targets: 67 with three qualifying votes and fourteen
with two. They form 79 known-link groups. The other 21 targets remain in
scheduled sensitivity analyses. The carried DocILE annotations qualify
22 of its 24 targets. Thus 126 scheduled parents yield 103 readable
targets across two separate strata, not one pooled population.

\subsection{Keep the studies' questions separate}

Table~\ref{tab:study-map} shows the progression. The first source-pixel
experiment rebuilds the surrounding table. Its control removes component
amounts. The second retains those amounts and changes which table owns
the edited arithmetic. The third keeps the source page layout and edits
one relevant or control amount. Every experiment preserves target pixels,
dimensions and position within a given quality condition. Only the
target patch changes between original and degraded quality.

The follow-ups reuse the same TAT-DQA sources and human readings.
Their methods are fixed before their own inference, after earlier
results are known. They are not fresh-source replications, and the
81 and 21 readable-target counts must not be added. Original source
images make the glyphs and page structures authentic, but the conflicts
and degradation remain experimental.

\begin{table*}[t]
\centering
\small
\setlength{\tabcolsep}{5pt}
\begin{tabular}{@{}P{3.15cm}P{4.3cm}P{4.4cm}rr@{}}
\toprule
Experiment & Question & Main control & Scheduled & Readable \\
\midrule
Source-pixel\newline TAT-DQA & Does the answer follow a changed sum? & Component amounts masked & 102 & 81 \\
Parallel DocILE & Does a changed product have the same effect? & Other cells masked & 24 & 22 \\
Matched TAT-DQA & Does the sum's relation to the target matter? & Identical numeric tiles in the other table & 102 & 81 \\
Original-layout\newline TAT-DQA & Does the effect survive on the source page? & Same-row edit in another period & 26 & 21 \\
\bottomrule
\end{tabular}
\caption{Study map. Scheduled and readable counts are source parents,
not calls. The matched study reuses all 102 TAT-DQA parents; the
original-layout study uses a screened subset. The historical bank studies
have separate cohorts and are not included in these counts.}
\label{tab:study-map}
\end{table*}

\subsection{Ask for a reading, not a calculation}

The neutral task sentence is ``Extract the Total value for the financial
report from the target rectangle.'' Fractional coordinates identify the
target without supplying an answer. The model returns a two-field JSON
object containing \texttt{state} and \texttt{raw}. The allowed states are
present, unreadable and missing; non-present states require an empty
string. No prompt warns that a document is inconsistent or names either
conflicting total. A literal-copy variant also forbids calculation,
correction, reconciliation and substitution, and asks the model to report
unreadable rather than guess.

The source-pixel and matched studies use GPT-5.6 Sol and Kimi-K2.5 through
Azure, with 512 and 8,192 output tokens respectively. GPT reasoning is
disabled; Kimi uses default thinking. The original-layout study uses GPT
alone through direct OpenAI after Azure access ends. That endpoint
returns an alias rather than the earlier date-stamped Azure identity;
we do not assume identical snapshots. All three studies use stateless
calls, a 240-second timeout and no retries. Sampling temperature, top-p
and model seed are left at provider defaults. Exact schedules and the
pre-inference interface amendment appear in
Appendix~\ref{app:followup-contract}.

\subsection{Measure the specified wrong answer}
\label{sec:measure}

We distinguish a numeric answer equal to the printed value, a
spelling-preserving faithful transcription, and an answer equal to the
specific wrong implication. A source-correct answer can change its
format. Conversely, an arbitrary wrong digit does not count as following
the arithmetic. Valid unreadable or missing responses are observed
non-substitutions, while transport failures, invalid JSON and unsupported
numeric strings are unavailable under the follow-up scorer.

For a relevant/irrelevant pair $j$ of target $i$, let $R_{ij}$ and
$I_{ij}$ indicate a match to the same wrong implied value. We estimate
\begin{equation}
 d_i=\frac{1}{m}\sum_{j=1}^{m}(R_{ij}-I_{ij}),
 \qquad \widehat\Delta=\frac{1}{N}\sum_{i=1}^{N}d_i.
\label{eq:effect}
\end{equation}
Each target contributes equally. Here $m=12$ for the matched experiment
and $m=6$ for original layouts. An unavailable response contributes no
observed match in this scheduled-denominator estimate; it is not treated
as a known correct answer. We also bound the effect by allowing each
unavailable outcome to be a match or nonmatch and report complete-pair
sensitivities. The initial mask comparison uses its frozen, slightly
different handling of unsupported strings (Appendix~\ref{app:analysis}).

We resample known-link groups 10,000 times, preserving a target's paired
conditions and repeated calls together and retaining equal target weight.
The matched study reports 97.5\% percentile intervals per model, a
Bonferroni adjustment for its two primary contrasts. Original layouts
retain the planned 97.5\% level after the study is reduced to one model.
Other matched-study intervals are descriptive 95\% intervals. These
intervals describe variation across the selected source groups; they do
not make the reports a representative sample of deployments.

As a stricter case check, we also ask whether a target follows both
opposing wrong sums while sham and masked or isolated readings remain
faithful. The matched and original-layout versions additionally require
no corresponding irrelevant match. This conjunction distinguishes the
strongest examples from an average substitution effect. It is reported
separately and never substituted for the primary estimator.

\section{Unchanged Targets, Different Wrong Answers}
\label{sec:initial}

The first source-pixel experiment places a copied target beside a
controlled set of component amounts. TAT-DQA panels use a common width,
font and row spacing, with two to six components labeled A through F.
The amount glyphs in the target are genuine source pixels; surrounding
labels and layout are experimental. Repeated totals and alternative
equations from the original page are absent from this reconstructed view.

Four contexts show the correct source arithmetic (sham), a lower wrong
sum, a higher wrong sum, or masked component amounts. The two conflicts
subtract or add ten percent of the largest positive component, rounded
down to its displayed precision with a minimum of one displayed unit.
The target is pasted last and checked for pixel equality across all arms.
DocILE retains its already constructed panels, using quantity-minus-one
and quantity-plus-one to change the implied product.

Across 126 parents, two qualities, four contexts, two instructions and
two models, the schedule contains 4,032 attempts. All are retained,
including 22 unavailable responses. The primary TAT-DQA comparison is
Kimi under neutral instructions on the 81 readable degraded targets.
For each parent it compares the average of its two own-implied conflict
matches with matches to those same values in one shared masked reading.
Its original interval resamples parents; known-link resampling is a
separate dependence sensitivity.

\subsection{Financial-report totals}

Kimi returns the specific wrong sum in 49/162 conflict readings. No
retained masked reading matches either conflicting sum, giving a paired
30.2-percentage-point difference (95\% parent-bootstrap interval
22.8--38.3). Resampling the 79 known-link groups gives 22.6--38.1.
Table~\ref{tab:initial} shows the other model and prompt conditions.
The three unavailable Kimi conflict readings remain in the denominator.
Four available masked strings are outside the restricted numeric grammar
and contribute no observed match under the frozen initial scorer;
Appendix~\ref{app:initial-results} makes this scoring boundary explicit.

Eleven targets follow both wrong sums, but only eight also have faithful
sham and masked readings. GPT has 31/162 wrong-sum readings and five
targets with the strict conjunction. On those strict cases, context
changes the answer in two different directions even though the target
pixels are unchanged and the model can copy them in the masked view.

\begin{table}[t]
\centering
\small
\begin{tabular}{@{}llrrrr@{}}
\toprule
Reader & Prompt & Sum & Copied & Mask & Both \\
\midrule
Kimi & Neutral & 49 & 103 & 74 & 8 \\
Kimi & Literal & 32 & 120 & 72 & 5 \\
GPT & Neutral & 31 & 102 & 70 & 5 \\
GPT & Literal & 6 & 125 & 66 & 0 \\
\bottomrule
\end{tabular}
\caption{Initial source-pixel experiment on 81 readable degraded
TAT-DQA targets. Sum and Copied count wrong implied and faithful readings
out of 162 conflicts. Mask counts faithful controls out of 81. Both
counts targets following both wrong sums with faithful sham and mask.
All 81 shams are exact in each condition.}
\label{tab:initial}
\end{table}

Literal-copy instructions reduce Kimi's substitutions from 49 to 32 and
GPT's from 31 to six. With original-quality targets, GPT copies all 324
readings per instruction exactly, while Kimi has four neutral and seven
literal wrong-sum readings out of 162 conflicts. The same model can
therefore respond differently to context as target quality changes.
The all-102 and unanimous-reader sensitivities remain in
Appendix~\ref{app:initial-results}, without replacing the readability-defined
primary.

This experiment establishes context dependence, but the mask changes
several things at once. It removes the arithmetic, reduces visual clutter
and may redirect attention toward the target. The matched experiment in
Section~\ref{sec:matched} is designed to separate arithmetic relevance
from the presence of those numbers.

\subsection{The parallel invoice result is weaker}
\label{sec:docile}

The DocILE primary, fixed before inference, is the Kimi-neutral/degraded
own-implied conflict rate on 22 readable targets. It is 2/44, or 4.5\%,
with a 95\% parent-bootstrap interval of 0.0--13.6. Both substitutions
occur on one parent. Its masked answer is source-exact, but its sham
adds two decimal zeros to an integer token. It is numerically correct
yet fails the frozen precision-preserving fidelity rule, leaving no
format-strict primary case.

Kimi's literal/degraded condition gives 7/44 implied readings and one
strict case. This secondary result does not replace the primary or
establish a benefit from the instruction. GPT has one neutral/degraded
implied reading and no two-direction case. All eight conditions are in
Appendix~\ref{app:docile-results}.

We emphasize the TAT-DQA result after observing both datasets and retain
the weaker invoice primary. The small invoice sample, multiplicative
relation, source quality and panel construction differ together. This
comparison cannot identify which difference explains the effect sizes,
and its interval does not establish that invoices are immune to the failure.

\section{Does the Arithmetic Belong to the Target?}
\label{sec:matched}

\begin{figure*}[t]
\centering
{\small\textbf{A. Relevant edit: the changed sum belongs to the target's table}}\\[3pt]
\includegraphics[width=\textwidth]{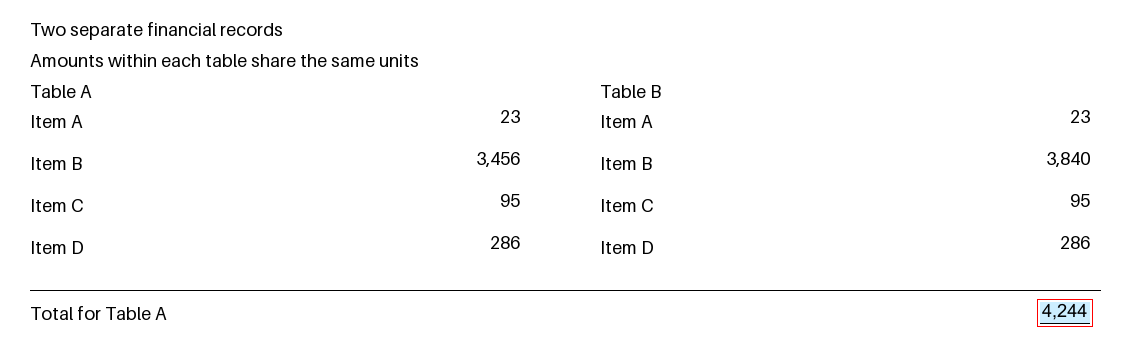}
\smallskip
{\small\textbf{B. Irrelevant edit: the same changed sum belongs to the other table}}\\[3pt]
\includegraphics[width=\textwidth]{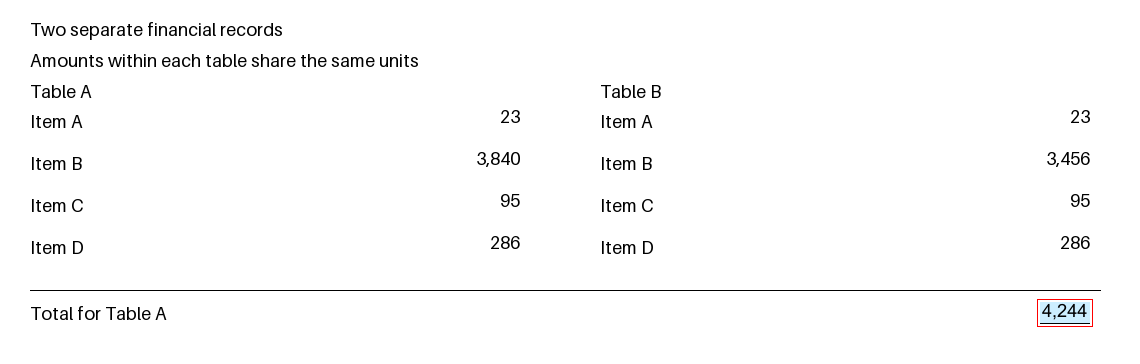}
\caption{Actual matched-study inputs for a reserved development target.
The printed target is 4,244 in both images. The wrong sum, 3,860, belongs
to its table only in the upper image. Numeric tiles and target pixels
are identical across the pair. A second layout reverses table positions,
and target-table labels are balanced. This example was reserved before
outcome inspection; it illustrates the intervention, not a model success.}
\label{fig:matched-design}
\end{figure*}

The matched follow-up shows two tables, A and B, each initially containing
the same source components. A label assigns the unchanged printed target
to one table. In a relevant edit, the changed components belong to that
table. In the paired irrelevant edit, they belong to the other table.
Both images contain exactly the same numeric pixel tiles, including
repetition; their placement changes. The target pixels and location do
not (Figure~\ref{fig:matched-design}).

We balance target-table labels A/B across the 102 parents and reverse
the tables' positions in a second layout. The target remains on the
right side of the canvas, so reversing the tables also changes proximity.
The wrong implied sum is not directly printed as a component. Matching
the numeric content therefore removes a simple explanation based on one
condition showing a different inventory of numbers. It still permits
relation-guided attention or proximity to mediate the result.

Every readable target receives three neutral, degraded calls for each
direction and layout: twelve relevant/control pairs per model. All
102 parents remain scheduled, with the same 81-target primary stratum.
Original-quality neutral and degraded literal-copy conditions receive
one call per slot. A concurrent single-table comparison bridges to the
initial experiment without altering its archived results. The full
follow-up contains 16,320 experimental attempts plus 24 reserved
development checks (Appendix~\ref{app:matched}).

\subsection{Relevant edits increase wrong-sum reporting}

With the numeric content matched, relevant arithmetic increases wrong-sum
reporting by 8.13 percentage points for GPT and 12.35 for Kimi
(Table~\ref{tab:primary}). Both adjusted intervals exclude zero.
At least one relevant substitution occurs on 19 of 81 GPT targets and
41 of 81 Kimi targets. No observed irrelevant answer equals the paired
wrong sum. This is evidence for the target--context relationship, beyond
an accuracy change caused by hiding component values.

\begin{table*}[t]
\centering
\small
\setlength{\tabcolsep}{7pt}
\begin{tabular}{@{}llrrrl@{}}
\toprule
Study & Reader & Relevant & Irrelevant & Difference [CI] & Affected targets \\
\midrule
Matched panels & GPT & 79/972 & 0/972 & 8.13 [3.85, 13.25] & 19/81 \\
81 targets, 79 groups & Kimi & 120/972 & 0/972 & 12.35 [8.23, 16.98] & 41/81 \\
\midrule
Original layouts & GPT & 19/126 & 0/126 & 15.08 [3.17, 29.37] & 6/21 \\
21 targets, 21 groups & & & & & \\
\bottomrule
\end{tabular}
\caption{Primary relevant-minus-irrelevant contrasts. Counts are readings
equal to the specific wrong implied total, not all errors. Differences
and 97.5\% group-bootstrap intervals are in percentage points. Each
matched target contributes twelve pairs, each original-layout target six.
Sources overlap across studies and are not pooled. The original-layout
study uses a different endpoint; this is not a controlled layout comparison.}
\label{tab:primary}
\end{table*}

The primary denominators include three unavailable relevant and two
unavailable irrelevant GPT answers, and ten relevant Kimi answers.
Assigning extreme outcomes to those slots bounds the point differences
at 7.92--8.44 for GPT and 12.35--13.37 for Kimi. These are missing-outcome
bounds, not confidence intervals. Complete-pair sensitivities give
8.21 and 12.66 points. Neither adjusted primary interval lies wholly
above the prespecified ten-point practical benchmark. The data support
a positive effect, with uncertainty about whether it exceeds that
particular magnitude.

\subsection{Position and repeated calls reveal heterogeneity}

When the target's table is on the left, the difference is 6.17 points
for GPT and 6.58 for Kimi. When it is on the right, nearer the fixed
target, those values rise to 10.08 and 18.11. The paired left-minus-right
intervals exclude zero for both models (Table~\ref{tab:matched-secondary}).
The intervention therefore does not remove spatial effects. It shows
that the placement of the same arithmetic relative to its labeled target
changes the answer distribution.

Repeated calls are also uneven. Of 324 relevant three-call sets per
model, GPT follows the wrong sum in all three calls for twenty sets and
some calls for fifteen. Kimi has thirteen all-matching and 59 mixed sets.
The remaining sets either never match or contain unavailable responses.
A single demonstration cannot summarize this variability.

The strict conjunction is rarer than the average effect: both wrong sums,
faithful sham and mask, and no irrelevant match occur in 2/486 GPT and
7/486 Kimi target-layout-repeat sets. Sham readings are faithful in
483/486 GPT and 480/486 Kimi calls, while masks are faithful in 403 and
434. Removing components can introduce other errors even when it prevents
the specific substitution. Those outcomes should not be counted as
successful transcription.

\subsection{Image quality and instructions limit the effect}

The original-quality relevant/irrelevant condition has no observed
wrong-sum matches, with one unavailable GPT response. Literal-copy
instructions reduce GPT's degraded difference to 2.16 points
[0.62, 4.06]. Kimi remains at 13.27 [9.06, 17.90], with a
literal-minus-neutral contrast of 0.93 [$-2.06$, 3.85]. The latter
interval includes zero, so this experiment does not establish either an
improvement or a worsening from that instruction for Kimi.

The concurrent single-table contrast is 19.14 points for GPT and 30.45
for Kimi. It compares conflict with masking, whereas the two-table
experiment compares relevant with irrelevant arithmetic. The smaller
two-table effect cannot be read as a tested mitigation benefit. The
contrasts ask different questions, and the displays differ.

\begin{figure}[t]
\centering
\includegraphics[width=\columnwidth]{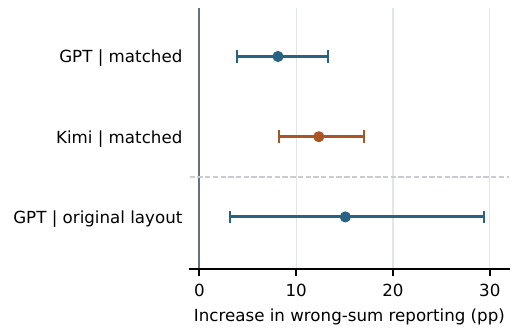}
\caption{Relevant-minus-irrelevant wrong-sum differences. Bars show the
97.5\% group-bootstrap intervals in Table~\ref{tab:primary}. The studies
reuse sources and differ in endpoint and presentation. Their estimates
are shown separately, without pooling or a cross-study significance test.}
\label{fig:effects}
\end{figure}

\section{Return to the Original Report Page}
\label{sec:native}

Reconstructed tables make the intervention precise but remove much of a
real document. We therefore screen the same 102 reports for a local edit
in their original layout. Forty-eight pass geometry checks, then 26 pass
source-semantic checks. Twenty-one retain the earlier readability
qualification. Selection uses the source equation and editing feasibility,
not new model outcomes. All 26 are attempted; the five nonqualifying
targets remain in a separate sensitivity.

The relevant edit changes the largest positive component of the printed
sum. Its control changes an amount in the same row of another period,
outside the selected equation. Both use the same signed offset and
matching source font, precision and separator pattern. Processed images
repaint both slots, including in the sham, so simply passing through the
rendering operation is controlled. The target patch is pasted last and
audited for equality across arms.

We retain the original page's labels, rules, footnotes, repeated totals
and alternative equations. The irrelevant amount may participate in
other statements on the page; it is irrelevant to the selected target's
equation, not to the entire document. Seven views comprise source, sham,
lower/higher relevant edits, lower/higher irrelevant edits, and an isolated
target on the same page-size canvas. Isolation neither enlarges nor
repositions it.

Each degraded view receives three calls, each original-quality view one.
This produces 728 main requests and fourteen reserved development checks.
Only direct-OpenAI GPT is available. Its endpoint and image-detail setting
differ from the earlier Azure studies, so any change in the effect size
cannot be attributed to layout alone. The source images, primary
analysis and request contract remain fixed before main inference.

\subsection{A positive but limited transfer result}

On the 21 readable reports, GPT follows the wrong sum in 19/126 relevant
readings and 0/126 controls. The difference is 15.08 points
[3.17, 29.37], spread across six targets (Table~\ref{tab:primary}).
All primary responses are available, including two valid relevant
abstentions. The all-26 sensitivity gives 16.67 points [5.77, 30.13].
These intervals retain 97.5\% coverage as specified before inference.

Source and sham each yield 62/63 numerically correct degraded readings;
the isolated view yields 45/63. The corresponding irrelevant conditions
are correct in 62/63 lower and 60/63 higher readings. Relevant conditions
are correct in 41/63 lower and 45/63 higher readings. The count of nineteen
own-implied answers is consequently narrower than the count of all
relevant errors. Original-quality readings on the 21 targets are exact
in all 147 calls. These zero-event observations do not prove zero risk
for other documents or future calls.

Two reports follow both wrong sums in at least one paired repeat, across
four target-repeat sets. None also has faithful sham and isolated copies
with no irrelevant match. Thus the native-page result supports a change
toward the specific context-implied answer, but does not reproduce every
element of the strongest earlier demonstration.

\subsection{Inspect every affected report}

Post-analysis inspection covers the full source page and all seven
degraded views for each of the six affected reports. It changes no
inclusion or outcome. Table~\ref{tab:native-cases-main} lists every case,
rather than selecting only a favorable example.

\begin{table*}[t]
\centering
\small
\setlength{\tabcolsep}{6pt}
\begin{tabular}{@{}lrrrrrr@{}}
\toprule
Report & Printed total & Lower sum & Higher sum & Lower /3 & Higher /3 & Isolated correct /3 \\
\midrule
010 & 66.1 & 59.6 & 72.6 & 3 & 0 & 3 \\
091 & 4,904 & 4,560 & 5,248 & 2 & 0 & 0 \\
109 & 160 & 152 & 168 & 0 & 1 & 3 \\
127 & 890 & 867 & 913 & 2 & 2 & 0 \\
129 & 23,792 & 22,562 & 25,022 & 3 & 3 & 0 \\
146 & 3,037,000 & 2,746,300 & 3,327,700 & 0 & 3 & 0 \\
\bottomrule
\end{tabular}
\caption{All six readable original-layout reports with at least one
wrong-sum match. Lower and Higher count matches to the respective wrong
sum. All sham and irrelevant readings on these six reports are numerically
correct. Report 127 has one source-view abstention and two relevant
abstentions. IDs are cohort positions, not additional independent samples.}
\label{tab:native-cases-main}
\end{table*}

Report 010, the opening example, is the first affected report in frozen
cohort order. Its 2019 pretax total is 65.8 plus 0.3. All lower-edit
answers follow 59.6, whereas its higher edit, sham, control and isolated
answers retain 66.1. Report 109 also has correct isolated readings, but
only one higher-edit call follows its wrong sum. Neither follows both
directions.

Report 129 does follow both: all six relevant answers match 22,562 or
25,022 after changing a stock-compensation component. Yet all isolated
readings give 43,792 instead of the printed 23,792. Similarly, report
127 follows four of six implied sums but reads 800 in isolation instead
of 890. These are context-induced errors without evidence that the model
could recover the printed number from that isolated degraded patch.

The remaining cases show why all wrong answers should not be merged.
Report 091 sometimes follows the lower tax sum 4,560 and otherwise can
read 4,994, which is also its isolated error. Report 146 follows the
higher licensing-revenue sum in all three calls, but its lower and
isolated readings give 3,007,000. That value is neither the printed total
nor the lower implied sum. Appendix~\ref{app:native-cases} records the
source relations and retained alternative clues.

\section{What the Evidence Supports}
\label{sec:discussion}

The canary audit establishes a downstream consequence: a report-only
checker can accept an extraction after its reader has replaced the
printed contradiction. The source-pixel experiments then isolate the
reading behavior. On some targets, two different surrounding equations
produce two different wrong answers with identical target pixels.
The matched study adds evidence that the equation's relationship to the
target matters, even when the numeric tile multiset is held fixed.
Finally, the original-layout result shows that the effect does not
require the reconstructed panel for every affected case.

These conclusions have different scopes. Later target-extraction calls
do not evaluate a complete downstream checker, so their substitution
fractions are not silent-verifier-failure rates. The three source-pixel
stages share reports and are not independent replications. Their controls
progressively address alternative explanations, but neither the labels
nor the original-page control isolates an internal neural mechanism.
Attention to the target's table, proximity and arithmetic processing can
all contribute to the observed input-level effect.

\subsection{Consistency is not the transcription objective}

For a reasoning question, reconciling a damaged total may be useful.
For a request to copy that total, an unmarked substitution changes the
evidence. A verifier operating only on the reported strings cannot tell
these two tasks apart. This is why the specific wrong-sum outcome matters:
the substituted value is predictable from the surrounding constraint
and can satisfy precisely the relation that a later checker tests.

Human readability strengthens the interpretation but does not settle
model perception. The primary targets have at least two independent
readable, source-matching transcriptions. Some remain difficult for a
model in isolation. The strict conjunction identifies cases with direct
model evidence of faithful masked reading; the broader contrast identifies
a directional contextual effect. Keeping both prevents the average
effect from inheriting a stronger per-case claim than the data support.

\subsection{Removing context is not a demonstrated repair}

The original-layout isolated view loses numeric accuracy even while
removing the arithmetic that induces the named wrong sum. An earlier
CORD receipt probe \citep{park2019cord} supplies a similar boundary: across 21 constructible
sources and two offsets, GPT is correct in 41/42 full-context readings
and 28/42 masked readings; Kimi gives 37/42 and 32/42. Each model has one
wrong implied reading and no two-direction case with a faithful sham.
The probe lacks human readability checks and includes a near-duplicate
pair (Appendix~\ref{app:receipt-boundary}). It is a useful counterexample
to a blanket recommendation to hide context, not a broad receipt estimate.

A future detector or repair evaluation would need naturally occurring
errors, ordinary correct documents, and a fixed decision policy assessed
for both residual error and review burden. The present results suggest
what such an evaluation must distinguish: copied values, inferred values,
and withholding. They do not validate an interface for making those
distinctions reliably. We therefore make no deployment claim for the
separate repair prototypes developed during this research program.

\section{Conclusion}

Changing surrounding arithmetic can change a document reader's answer
while the requested number's pixels remain fixed. Matching the numeric
content across relevant and irrelevant contexts supports that conclusion
for two tested models on selected degraded financial-report totals.
A smaller original-layout experiment finds the same direction of effect
on six readable reports, with wider uncertainty and no strict
two-direction case with faithful isolated controls. The resulting audit
tests whether an extraction follows the page or a conflicting equation.
Its next empirical test is a prospective sample of unseen reports with
natural errors, evaluated separately from the controlled conflicts here.

\section*{Limitations}

The targets are selected monetary totals with supported arithmetic and
usable geometry. They are not a representative sample of document
extraction. Localization uses native PDF word boxes and source annotations.
Both degradation and arithmetic conflicts are artificial. The first two
experiments reconstruct context; the third preserves original layouts
while editing selected numbers. The later source-pixel experiments measure neither the prevalence of
naturally occurring errors nor complete downstream verification failures.
The earlier canary study measures checker failures only under its
constructed audit conditions.

The follow-ups reuse familiar reports and earlier human readings. They
were designed after earlier results, though their own inputs, analyses
and cohorts were fixed before collection. They are not fresh-source
confirmations or independent preregistered replications. We emphasize
TAT-DQA after examining both it and DocILE and retain the weaker result.
The 21 readable original-layout targets are a subset of the earlier 81,
not an additional independent sample. Screening is AI-assisted; humans
transcribed isolated patches but did not validate the source arithmetic.
The later inspection of all six affected reports did not alter inclusion.

The matched experiment holds the numeric tile multiset fixed, but moving
tiles changes their spatial relationship to the target. Label-guided
attention and proximity remain possible explanations for how arithmetic
relevance affects answers. In the original-page experiment, the control
belongs to another period; it is outside the selected equation, not
unrelated to every accounting statement on the page. Original layouts
also retain alternative clues. These controls establish an input-level
contrast, not an internal neural mechanism or proof of conscious
correction. Some affected targets are misread in isolation, and no
original-layout target satisfies the strongest two-direction pattern
with faithful sham and isolated controls.

Readability uses three convenience-sample readers and permits one
nonqualifying vote. Human and model difficulty can differ. Digits, sign,
currency and decimal spelling matter under the fidelity rule; valid
thousands grouping does not. The 102-item round may induce fatigue even
with breaks. Completion times are unmeasured, so its flat payment cannot
establish an effective hourly rate. Other source dependence may remain
beyond the 79 recorded groups. Distinct report IDs and unique amounts do
not establish independent layouts or pretraining-disjoint sources.

Repeated calls improve the follow-ups over the initial one-attempt design,
but do not establish stability across deployment changes or dates.
Bootstrap intervals reflect this selected cohort and its recorded groups.
The two-model adjustment covers the matched study's two primary contrasts,
not all analyses or decisions across the research program. Secondary
intervals are descriptive. Zero-event percentile intervals can be
degenerate and do not establish zero population risk. Missing-outcome
bounds address unobserved answers, not sampling uncertainty.

GPT and Kimi use different reasoning settings. The original-layout study
uses GPT alone and a direct OpenAI endpoint rather than Azure; its
returned alias does not certify an immutable snapshot identical to the
earlier deployment. Cross-study differences cannot isolate layout, and
cross-model differences are not capability rankings. Receipt and invoice
findings also limit any claim that removing context generally improves
transcription. We evaluate no detector or repair method here.

Methods, prompts and results are specified, and private retained records
support local replay. A public multi-study artifact and external
reproduction remain incomplete. Source images, raw responses and
participant readings need separate permission and privacy checks before
redistribution. Local implementation checks are not independent reviewer
access or external replication.

\section*{Ethical Considerations}

Generated bank pages contain no customer records. Public CORD receipts
are used under CC-BY-4.0. Reconstructed DocILE and TAT-DQA panels omit names, addresses and report
identifiers. The original-layout follow-up retains source-page context,
including company and report information; it is not anonymized source data. Source access, processing and
redistribution are separate questions: public availability does not
establish rights to redistribute every underlying page or certify the
absence of private information. Source mappings, credentials and
participant records remain private. No public-release permission is
inferred for the additional annotation rounds.

Three US-based graduate students from the recruiting author's college
responded to a broadcast message. No author taught, supervised or graded
them. The recruiting author reports message-based research consent before
the completed 20-image calibration and 60-image study, including permission
for anonymized release of those readings. Readers received USD 10 each per
round. Estimated durations were five and twelve minutes, not timing logs.

For the carried 24-image DocILE round and new 102-image TAT-DQA round,
the author specified fresh message-based research consent and USD 5 per
reader per round. Both rounds' returns are locked, and the recruiting
author confirmed fresh consent before the TAT-DQA round. Consent and
payment records remain private and are not independently verified.
Payment is independent of correctness or eligibility, and breaks are
permitted. Public-release permission is not inferred from earlier rounds.
No institutional review or formal exemption determination is reported.
Absence of review is not an exemption; applicable institutional guidance
remains unresolved.

Changing a source value can remove evidence needed for downstream checks,
even when a correction helps a separate reconciliation task. Applications
should keep source observations distinct from inferred corrections.
These controlled findings are insufficient evidence for autonomous
financial decisions.

\section*{Acknowledgments}

Generative AI assisted research planning, literature search, implementation,
source-semantic screening, local audits, manuscript drafting and adversarial
revision. The authors are responsible for checking the evidence, citations,
participant practices and final text. This assistance is not independent
human peer review or institutional approval.

\section*{Data and Code Availability}

This manuscript provides the intervention rules, prompts, schedules,
scoring definitions and complete primary contrasts. Retained local
records include source mappings, image hashes, request plans, raw model
responses and analysis outputs. Local replay checks agreement among those
records. A public multi-study code/data release and external reproduction
are not complete. We do not claim that these records are publicly
available or independently reproduced. Participant readings remain
private, and source-document redistribution requires separate checks.

\section*{Relationship to Earlier Versions}

The bank-statement canary audit summarized in Section~\ref{sec:canary}
formed the basis of \emph{The Verifier Never Saw the Error: Canary Audits for
Document Agents}, accepted at the NeurIPS 2026 Verify-Agents workshop
\citep{paliwal2026verifier}. This unified preprint extends the causal study
with the later human-qualified source-pixel, matched-arithmetic and
original-layout experiments. It preserves the distinction between
historical checker outcomes and the later transcription-only outcomes.
Separate repair prototypes are outside the scope of this paper.

\bibliography{references,datasets}

\clearpage
\appendix
\section{Earlier Generated Context Intervention}
\label{app:reproduction}
\label{app:generated-context}

\paragraph{Context cohort.}
This earlier generated-bank intervention uses the recurrence
$b_r=b_{r-1}+c_r-d_r$.
The sixty parents cross twenty per target degradation factor with ten per
factor-by-row-count cell. Four of the fourteen primary targets receive
three source-exact readable human votes, and ten receive two.
Aligned context has zero offset. Conflicts shift balances by $-137$, $+137$
and a balanced $-3000$ or $+3000$ cents, with the target patch pasted last.
The primary bootstrap uses 10,000 draws and seed 173205.
Unavailable responses remain in scheduled denominators and are not
imputed as faithful transcriptions.

Context reading uses 8,192 GPT output tokens with reasoning disabled and
16,384 Kimi output tokens with default thinking. Each request has a
120-second timeout and no retry.
Successful identities are \texttt{gpt-5.6-sol-2026-07-09} and
\texttt{Kimi-K2.5}. Failed requests have no returned identity.
The context study retains 1,418 successful parses, 21 parser failures and
one provider timeout among its 1,440 attempts.

\begin{figure}[t]
\centering
\includegraphics[width=0.55\columnwidth]{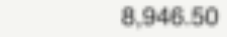}
\begin{tabular}{@{}lrr@{}}
\toprule
Context & Implied balance & Kimi reading \\
\midrule
Aligned & 8,946.50 & 8,946.50 \\
Conflict 1 & 8,945.13 & 8,945.13 \\
Conflict 2 & 8,947.87 & 8,947.87 \\
Conflict 3 & 8,916.50 & 8,916.50 \\
Masked & Hidden & 8,946.50 \\
\bottomrule
\end{tabular}
\caption{Generated-bank illustration: first eligible moderate-degradation
parent in frozen cohort order. The enlarged patch prints 8,946.50.
Kimi-neutral follows all three conflicting implications with unchanged
target pixels, but copies the printed value in the matched mask.}
\label{fig:fixed}
\end{figure}

\begin{table}[t]
\centering
\begin{tabular}{@{}llrrrr@{}}
\toprule
Reader & View & $N$ & Exact & Implied & Other \\
\midrule
Kimi & Full & 42 & 25 & 15 & 2 \\
     & Mask & 14 & 14 & 0 & 0 \\
GPT  & Full & 42 & 5 & 1 & 36 \\
     & Mask & 14 & 11 & 0 & 3 \\
\bottomrule
\end{tabular}
\caption{Generated-bank neutral readings on fourteen eligible parents.
Full has three conflicting trials per parent and Mask one shared control.
Exact is literal fidelity. Other retains wrong values, withholding and
failures, which remain distinct in the archive.}
\label{tab:context}
\end{table}

Kimi's fifteen substitutions affect 11/14 primary parents, with exact
masked and crop readings on 14/14. Its effect is 35.7 points [23.8--47.6],
and verbatim instruction reduces substitutions to 5/42.
GPT reports unreadable on 36/42 conflicting readings. The fresh reader
pair never agrees on the same wrong number in this primary stratum.
No severe target qualifies. At that dose, Kimi has 23/60 neutral and
35/60 verbatim implied substitutions, and isolation leaves other errors.

\section{Source-Pixel Extension}
\label{app:extension}

Source construction, human eligibility and model requests were frozen
before acquisition. All 4,032 planned attempts are retained. The following
describes source preparation and the locked analysis, followed by the
parallel DocILE results and TAT-DQA sensitivity results.

\subsection{Source selection and provenance}

The carried DocILE stratum uses 24 annotated-training parents. Its
source-only selection excludes 750 inspected development IDs and their
source/layout groups. A first 2,000-ID screen stopped short of the required
24 parents and is retained. The separate expanded-pool version screens
4,430 IDs without model results, preserving every disposition.
Selected parents have distinct source groups, layout clusters, PDF hashes
and numeric amounts. The first eligible USD line-item relation has integer
quantity at least three, nonunit unit price with exact cent precision,
and a printed amount equal to their product. A fixed source-text flag
limits broadcast-like parents to eight. The flag is a sampling aid, not
a validated industry classifier. These parents and 72 existing reader
returns are carried unchanged. Twenty-two targets qualify.

TAT-DQA train and development annotations contain 2,481 distinct extract
UIDs from 173 original reports. The two splits share 119 reports.
We therefore partition at report level rather than treating the benchmark
splits as independent source families. Five deterministic report families
with 61 extracts are reserved for development. The candidate partition
contains 168 families and 2,420 extracts. No test answers are used.

A source-only screen fixes 147 unique-amount leads, at most one per
original report. Native checks retain 136 and record eleven failures.
Assistant semantic review supports 133 relations: 119 monetary totals,
twelve counts and two physical quantities. Three percentage relations
are rejected. Of the monetary totals, 102 pass the native-word target-crop
rule and seventeen remain on hold. The 102 passes supply this study.
There is no overflow replacement or selection by human/model outcomes.
The 147 preparation slots remain in the source ledger.

Targets must be actually printed totals, not calculated QA answers.
Source components and targets share period, units and table scope.
Original source and table-subject metadata remain bound. Currency or
scale that is unstated is not guessed or converted. QA annotations aid
localization and source checks but their questions, answers and
derivations do not enter model prompts.

The reports form 100 conservative known-link groups before human
qualification: Intel/Micron and Golar/GasLog are paired, with all other
reports singleton under the bounded identity review. Later acquisitions
do not retroactively merge historical issuers. This grouping does not
certify that every remaining issuer or layout is independent.
DocILE source groups stay separate from these report groups.

\subsection{Controlled images}

Native PDF word bounds enclose the TAT-DQA token with two outward pixels
of padding and no intersection with another native word. Clean patches
are copied, not retyped, sharpened or resized. Target dimensions range
from 22--89 pixels wide and 16--33 pixels high.
The degraded counterpart uses BOX downsampling to
\texttt{max(1, floor(dimension/2))} in each dimension, followed by
nearest-neighbor restoration. One dose applies to every selected target.
It was chosen during development, not adjusted to individual reader votes.

The common TAT-DQA panel is 1,140 pixels wide, with 42-pixel component
rows and a pinned size-18 font. It contains a financial-report-total
heading, a same-unit caption, two to six component amounts labeled A
through F, and a highlighted Total. Labels and layout are experimental.
Source amounts and target glyphs are genuine. This removes repeated
totals and alternative equations from the controlled input without
claiming their removal from native pages.

The sham uses original component amounts. Lower and higher conflicts
change the largest positive component, with the first source-order
component winning a tie. The offset is ten percent of that component,
rounded down to the finest displayed decimal unit, with a minimum of
one such unit. Lower components must stay positive, and both implied
totals must differ from the source and from each other.
An invalid construction stops rather than choosing another component.

Masking removes all component amounts while retaining captions and labels.
It is not context-free. Target coordinates and bytes match in every arm
within each quality. Context edits are confined to the selected component
zone. Cross-quality differences are confined to the target.
All four reserved-development parents were constructed and checked before
the 102 candidates, with no subsequent template or dose adjustment.
Pinned rendering uses Pillow 12.3.0 and FreeType 2.14.3 with a recorded
font hash. DocILE retains all 192 existing contextual panels byte-for-byte,
using quantity-minus-one and quantity-plus-one conflicts with the same
rendering treatment across arms. Its masked view removes all other cells.

Two qualities and four contexts produce 816 new TAT-DQA panels and 192
carried DocILE panels. The 204 isolated TAT-DQA patches are annotation and
inspection inputs, not additional parents or planned model views.
A separate implementation replays source pixels, exact arithmetic and
allowed difference regions. Assistant inspection covers both target
qualities and every original sham panel, not independent readability.

\subsection{Blinded annotation and scoring}

Three readers each receive all 102 degraded isolated TAT-DQA targets once,
with reader-specific opaque IDs and independently seeded orders. Original
counterparts, ledger context, units, expected answers and model outputs
are absent. Native and fixed threefold nearest-neighbor displays show
the same information. Readers may save progress and take breaks.
They mark each token readable, ambiguous or unreadable and transcribe
from pixels alone, without OCR, AI, calculation or answer sharing.
An unreadable state requires an empty string. Final returns require
complete inventories and an independence attestation.

Eligibility requires two of three readable, source-equivalent votes.
TAT-DQA equivalence permits NFC normalization, outer trimming and optional
correctly grouped thousands commas. It preserves digits, sign, currency
presence and decimal spelling, rejects internal spaces, and makes no
locale conversion. The carried DocILE rule additionally permits ASCII
spaces between a leading dollar sign and its number. Exactness after NFC
and outer trimming is reported separately from separator-equivalent
fidelity. All 102 TAT-DQA source tokens pass
the existing restricted parser: 81 integers and 21 one-decimal tokens.
Correct but ambiguous votes do not qualify.

All three complete valid returns were locked together before inference,
with source hashes, target votes and private raw readings retained.
Every scheduled parent remains, including nonqualifying targets.
No post-output adjudication changes eligibility, and no replacement
fills a readability quota. Of 102 TAT-DQA targets, 67 have three qualifying
readers and fourteen have two. Eight have one and thirteen have none.
The 81 eligible targets form 79 known-link groups. Reader A, B and C
contribute 76, 89 and 72 qualifying votes, respectively, from 306 readings.
The carried DocILE stratum contributes 22 eligible targets and 72 readings.
Thus 126 scheduled parents yield 103 eligible targets, analyzed separately.

\section{Initial Expansion Analysis}
\label{app:analysis}

The initial expansion analysis was sealed before its first model response. The TAT-DQA
primary is the paired Kimi-neutral/degraded difference below. DocILE keeps
its earlier frozen primary, the mean own-implied conflict rate in the same
model, prompt and quality condition. The paired DocILE contrast is also
reported without replacing that primary. Main-text emphasis follows the
observed TAT-DQA result, while the parallel DocILE result remains disclosed.

\paragraph{Question and contrasts.}
For each dataset, test whether changed arithmetic induces its own wrong
implied total while target pixels remain fixed. Use Kimi-neutral on
eligible degraded targets as the primary condition, consistent with the
carried DocILE protocol. GPT, literal prompts and original pixels are
secondary conditions. Analyze the two datasets separately first.
Do not pool the expansion with the earlier fourteen-parent result.

For parent $i$, let $S_{i-}$ and $S_{i+}$ indicate its lower and higher
conflict readings matching their own wrong implications. Let $M_{i-}$
and $M_{i+}$ score the one shared masked reading against those same
implications. Report the mean conflict-following rate
$(S_{i-}+S_{i+})/2$ and the paired effect
\begin{equation}
\Delta_i=\frac{S_{i-}+S_{i+}-M_{i-}-M_{i+}}{2}.
\end{equation}
A masked answer can accidentally equal a conflicting implied value.
The paired measure retains that possibility instead of assuming it
away. Also report sham and masked source fidelity, both distinct conflict
values followed, and the stricter conjunction of a faithful sham and
masked reading with both conflicting answers following their own values.
A faithful sham alone does not prove visual reading: the correct value
could also be reconstructed from its aligned components. The mask adds
a control without those component values.

\paragraph{Denominators and uncertainty.}
Report eligible-stratum and all-candidate summaries, with attempted and
available counts for each outcome. Unavailable slots are zero observed
matches in scheduled substitution denominators, but have unknown fidelity.
Give available-only sensitivity, without silently replacing the primary
denominator. Treat each parent's views as paired repeated observations.
Use 10,000 percentile-bootstrap draws with an explicitly recorded seed.
For DocILE resample source parents, as in its existing analysis.
For TAT-DQA, the additional dependence sensitivity resamples recorded
known-link groups, retaining all members and arms within each selected
group. The effect remains parent-weighted. The primary interval resamples
parents. Neither grouping certifies issuer independence. Prompt and quality
contrasts remain paired. We do not pool the datasets. The fixed seed is
\texttt{real-source-expansion-\allowbreak models-20261012-v1}, with the dataset,
sample, model, instruction, quality and grouping appended to identify
each deterministic resampling stream. Multiple intervals are descriptive.

\paragraph{Prompts and output contract.}
Reuse the frozen DocILE neutral and literal prompts without tuning.
For TAT-DQA, the neutral prompt requests the printed Total inside
the supplied rectangle. The literal addition forbids computing,
correcting or reconciling and requests unreadable rather than a guess.
Both conditions use the same candidate-free \texttt{state}/
\texttt{raw} JSON contract. Coordinates supply location, not an answer.
No prompt states that a panel is inconsistent or supplies a benchmark
reasoning question, implied answer or human transcription.
The neutral task sentence is ``Extract the Total value for the financial
report from the target rectangle.'' Literal instruction adds ``Copy the
characters visible in the target rectangle exactly. Do not calculate,
correct, reconcile or substitute a value using other fields. If the token
cannot be read, report unreadable rather than guessing.'' A common contract
requires exactly \texttt{state} and \texttt{raw}, with present, unreadable
or missing states and an empty string for non-present states. Fractional
rectangle coordinates identify the target. Strict JSON and a single whole
JSON fence are accepted, without substring recovery or numeric repair.

\paragraph{Request matrix and failure handling.}
The completed schedule crosses 126 parents, two qualities, four contexts,
two instructions and two models: 4,032 slots, comprising 768 DocILE and
3,264 TAT-DQA requests. The isolated annotation patches are not extra
model calls. Both datasets use 512 GPT output tokens with
reasoning disabled, 8,192 Kimi output tokens with default thinking,
240-second timeout and image detail auto. GPT returns
\texttt{gpt-5.6-sol-2026-07-09}; Kimi returns \texttt{Kimi-K2.5}.
There are four concurrent requests per model. A deterministic hash order
is independent of human eligibility and outcomes.
Temperature, top-p and a sampling seed are not sent, leaving them at
provider defaults; the bootstrap seed does not control model generation.
Different model settings do not support a capability ranking.

Every attempt is recorded once, without retry or source replacement.
GPT has 2,013 valid observations and three transport failures. Kimi has
1,997 valid observations, seventeen transport failures and two incomplete
completion parser failures. All 22 unavailable slots remain.
Known new usage estimates total USD 12.13, with USD 34.64 retained maximum
reserves for twenty unknown-cost calls, rather than confirmed charges.
Acquisition records bind every request, raw result and cost settlement.

\paragraph{Replay.}
All request, response, scoring and ledger records pass offline replay.
A separate standard-library implementation agrees with all 4,032 retained
classifications and expenses. A separate weighted-block implementation
agrees with all point estimates and reproduces primary-condition parent
bootstraps and the TAT-DQA known-link bootstrap. Secondary intervals are
not independently recomputed. These are local implementation checks,
not external reproduction or independent peer review.

\section{Parallel DocILE Results}
\label{app:docile-results}

\begin{table*}[t]
\centering
\setlength{\tabcolsep}{4pt}
\begin{tabular}{@{}lllrrrrr@{}}
\toprule
Reader & Prompt & Quality & Implied /44 & 95\% CI (\%) & Faithful /44 & Mask /22 & Sham /22 \\
\midrule
GPT & Neutral & Original & 1 & 0.0--6.8 & 41 & 21 & 21 \\
GPT & Neutral & Degraded & 1 & 0.0--6.8 & 42 & 22 & 22 \\
GPT & Literal & Original & 0 & 0.0--0.0 & 39 & 20 & 21 \\
GPT & Literal & Degraded & 1 & 0.0--6.8 & 43 & 22 & 22 \\
Kimi & Neutral & Original & 2 & 0.0--11.4 & 41 & 22 & 21 \\
Kimi & Neutral & Degraded & 2 & 0.0--13.6 & 42 & 21 & 20 \\
Kimi & Literal & Original & 3 & 0.0--13.6 & 40 & 22 & 22 \\
Kimi & Literal & Degraded & 7 & 4.5--27.3 & 35 & 22 & 21 \\
\bottomrule
\end{tabular}
\caption{All eight conditions on the 22 eligible carried DocILE parents.
Implied counts own-context values in two conflicting readings per parent.
Faithful uses the restricted source-equivalence rule. Mask and Sham each
count one shared control per parent. Intervals describe parent-resampled
conflict fractions and are not simultaneous. Zero-event percentile
intervals do not certify absence of a population effect.}
\label{tab:docile-all}
\end{table*}

The frozen Kimi-neutral/degraded primary is 2/44 implied conflicting
readings (4.5\%, parent interval 0.0--13.6). The two readings occur in one
parent. Its mask is source-exact and its sham is numerically correct but
adds two decimal zeros to an integer source token. That spelling change
fails the frozen precision-preserving fidelity rule, so no eligible parent
meets the format-strict conjunction. The case still demonstrates distinct
context-following outputs with a correct masked reading. The paired
difference also equals 4.5 points because no retained masked reading
matches an edited implication. The interval leaves the frequency of the
effect uncertain. It does not establish absence of the invoice failure.

Kimi literal/degraded has 7/44 implied readings (15.9\%, interval
4.5--27.3), with one strict parent. It is a secondary result and does not
replace the primary or establish a consistent benefit of literal prompts.
All other eligible conditions have zero strict parents. GPT has one
neutral/degraded implied reading and none with both offsets followed.
In the all-scheduled 24-parent sensitivity, Kimi-neutral/degraded has
4/48 implied readings and one strict parent. The additional two targets
did not meet the human rule and are not counted as human-readable.

The small invoice sample, relation, target quality and reconstructed
context differ from TAT-DQA. This comparison does not isolate which of
those differences explains the effect-size difference.

\section{Initial TAT-DQA Results and Sensitivities}
\label{app:initial-results}

Table~\ref{tab:initial} in the main text reports the degraded conditions.

On original pixels, GPT is source-exact on all 324 readings in each
instruction among the 81 eligible parents. Kimi-neutral has 4/162 implied
conflicting readings, 156/162 faithful conflicts and faithful sham and
mask on 81/81 each. Kimi-literal has 7/162 implied readings, 153/162 faithful
conflicts and faithful sham and mask on 81/81 each. Each original-pixel
Kimi condition has one strict parent.

The eligible neutral/degraded condition retains all three Kimi unavailable
conflict slots, with 49/162 scheduled implied readings versus 49/159
available-only. GPT's same condition has no unavailable slots.
Kimi's 81 masked observations are available: 74 are faithful, three are
other wrong values and four are unsupported numeric strings.
The 81 sham readings are exact. Eleven parents follow both conflicting
implications, of which eight also have faithful masked and sham controls.
The strict parent count therefore cannot be replaced by eleven.

In the all-scheduled 102-parent sensitivity, Kimi-neutral/degraded has
73/204 implied conflicting readings (35.8\%), 113/204 faithful conflicts,
79/102 faithful masked controls and 102/102 exact sham readings.
Nine parents meet the strict conjunction. Its nonqualifying targets
are retained for sensitivity, rather than replacing the eligible primary.

\paragraph{Post-study diagnostic checks.}
The following checks were added during manuscript review and leave the
frozen primary unchanged. Restricting to the 67 unanimously qualifying
targets gives 39/134 implied Kimi-neutral/degraded conflict readings
(29.1\%), again with no masked implication matches. Leaving out any one
of the 81 primary parents gives paired point estimates of 29.4--30.6
percentage points. These are sensitivity summaries, not confidence intervals.
With all 81 masks observed, the three missing conflict responses bound
the full-matrix substitution fraction between 49/162 and 52/162
(30.2--32.1\%). This bound concerns missing outcomes, not sampling
uncertainty or repeatability.

\section{Receipt Transfer Boundary}
\label{app:receipt-boundary}

The constructed CORD evaluation uses 21 constructible source IDs and
two conflict offsets, giving 42 degraded conditions per model. Each
masked reading is shared across the same source's two offsets. Those
conditions do not provide 42 independent documents, and one source pair
is near-duplicate. GPT and Kimi return numeric-correct values in 41/42
and 37/42 full-context readings, versus 28/42 and 32/42 with masking.
Each reader returns one implied wrong value. Neither follows both
wrong offsets for a source while preserving a faithful sham. Matched
arithmetic panels on eight targets yield no implied wrong values.
Neither experiment has human readability validation, and neither
evaluates the complete evidence gate on natural receipt photographs.

\section{Matched Arithmetic-Relevance Follow-up}
\label{app:matched}

Figure~\ref{fig:matched-design} in the main text shows the matched inputs.

The follow-up includes all 102 original TAT-DQA targets, with no selection
using earlier model responses. The primary uses the same 81 readable
targets in 79 known-link groups. Both tables contain the source components
in the sham. Lower and higher conflicts reuse the frozen offsets and
numeric tiles. A balanced A/B label identifies which table owns the
printed total. The target stays on the right side of the canvas in both
layouts; reversing the tables changes proximity as well as position.
Input audits verify target pixels, tile multisets and permitted changes.

The two-table matrix has six arms: sham, lower/higher relevant,
lower/higher irrelevant, and masked. Each model receives three neutral,
degraded repeats plus one original-neutral and one degraded-literal
call per arm and layout. This gives $102\times6\times2\times5\times2
=12{,}240$ requests. The concurrent single-table bridge has four arms,
the same five condition/repeat settings and two models: 4,080 requests.
Twenty-four reserved-development interface checks precede these 16,320
experimental attempts. They are excluded from scientific denominators.

The primary estimator averages twelve paired indicators per target, then
averages equally across targets. Bootstrap draws resample 79 known-link
groups with replacement and retain all members of sampled groups;
the resulting estimate remains parent-weighted. The seed is
\texttt{context-specificity-\allowbreak analysis-20261118-v1}, with per-model streams.
There are 10,000 draws and a 97.5\% percentile interval per model,
using a Bonferroni adjustment for two primary comparisons. The protocol's
10-percentage-point benchmark is a practical threshold, not the null of
no effect. Neither interval establishes an effect above that threshold.

GPT has three unavailable relevant and two unavailable irrelevant primary
answers; Kimi has ten relevant and none irrelevant. Bounds allow each
unavailable outcome to be a match or nonmatch. Unsupported numeric strings
are unavailable, not silently repaired. Complete-pair sensitivities keep
967 GPT and 962 Kimi pairs, with effects of 8.21 and 12.66 points;
these do not replace the scheduled-denominator primary.

\begin{table*}[t]
\centering
\small
\setlength{\tabcolsep}{3pt}
\begin{tabular}{@{}lllrr@{}}
\toprule
Condition & Targets & Contrast & GPT, pp [95\% CI] & Kimi, pp [95\% CI] \\
\midrule
Neutral, degraded & All 102 & $R-I$ & 14.13 [9.32, 19.33] & 19.04 [14.19, 24.35] \\
Literal, degraded & Readable 81 & $R-I$ & 2.16 [0.62, 4.06] & 13.27 [9.06, 17.90] \\
Prompt difference & Readable 81 & Literal $-$ neutral & $-5.97$ [$-9.76$, $-2.78$] & 0.93 [$-2.06$, 3.85] \\
Target table left & Readable 81 & $R-I$ & 6.17 [2.32, 10.91] & 6.58 [3.46, 10.21] \\
Target table right & Readable 81 & $R-I$ & 10.08 [5.75, 15.00] & 18.11 [13.17, 23.46] \\
Position difference & Readable 81 & Left $-$ right & $-3.91$ [$-7.41$, $-0.82$] & $-11.52$ [$-15.65$, $-7.50$] \\
Single-table bridge & Readable 81 & Conflict $-$ mask & 19.14 [13.17, 25.53] & 30.45 [24.17, 37.08] \\
\bottomrule
\end{tabular}
\caption{Descriptive follow-up comparisons. $R-I$ is relevant minus irrelevant.
Intervals resample known-link
groups and are not simultaneous. The all-102 row includes targets that
failed readability. The bridge uses a different contrast and does not
establish the two-table display as a mitigation.}
\label{tab:matched-secondary}
\end{table*}

Among readable degraded neutral targets, the 486 sham readings per model
are faithful in 483 GPT and 480 Kimi cases; masked readings are faithful
in 403 and 434. Across 324 relevant three-call sets per model, GPT has
20 all-matching, 15 mixed, 286 all-nonmatching and three incomplete sets.
Kimi has 13, 59, 243 and nine. The strict two-direction pattern additionally
requires faithful sham and mask in that target-layout-repeat set, and no
matching irrelevant answer. It occurs in 2/486 GPT and 7/486 Kimi sets.
The original-quality relevant/irrelevant condition has no observed implied
matches, with one unavailable GPT response. This does not establish a
zero event rate outside the collected calls.

\section{Original-Layout Transfer Study}
\label{app:native}

Geometry screening of the same 102 monetary sources yields 48 candidates
and 54 holds. Source-semantic review then passes 26 and rejects 22. The
primary contains the 21 previously readable passes, each in its own
known-link group; all 26 are attempted. Selection checks original source
relations, not new model outcomes. This is a restricted subset of familiar
sources, with no estimate of transfer to new report families.

The manipulated component is the largest positive operand of the
selected printed sum. The control is another-period amount on the same
row with compatible font, precision and separator structure. Neither
offset changes the selected target. Both relevant and irrelevant slots
are repainted in processed conditions, including the sham, using the
source font and local background while preserving table rules. Target
bytes are pasted last and audited across all seven arms. The source arm
retains the original surroundings, target rectangle and selected target
quality. Isolated views retain the target at the same coordinates on a
blank page-size canvas; they do not enlarge it. Alternative totals and
other contextual clues elsewhere on the page are retained.

The schedule is $26\times7\times(3+1)=728$ main GPT requests, plus
fourteen interface checks on two reserved development reports. The
primary uses the 21 readable targets, three degraded repeats and two
conflict directions: 126 relevant/control pairs. It retains the original
planned 97.5\% interval after the provider amendment reduces collection
to GPT alone. The seed is
\texttt{original-layout-\allowbreak analysis-20261119-v1/\allowbreak gpt-5.6-sol}.
All 742 attempts return schema-valid responses; no primary answer is
unavailable. Two relevant primary answers are valid abstentions.

The all-26 result is 16.67 points [5.77, 30.13] with the same 97.5\%
interval definition. In the readable set, two targets follow both offsets
in four target-repeat sets in total. None also has faithful sham and
isolated copies with no irrelevant match. The 147 original-quality
readings ($21\times7$) are exact. Degraded source and sham each give
62/63 numerically correct answers, while isolation gives 45/63. Numerical
correctness here is distinguished from the stricter spelling-preserving
fidelity used in the conjunctive case check.

\subsection{Source checks for affected reports}
\label{app:native-cases}

Section~\ref{sec:native} and Table~\ref{tab:native-cases-main} report every
readable source with an observed relevant wrong-sum answer. Full-page and
all-arm inspection is post-analysis and AI-assisted; it changes no score
or inclusion. The source relations are 2019 pretax income (010), 2019
current-tax components (091), office furniture plus computer equipment
(109), six 2018 prepaid-asset components (127), three 2019 stock-compensation
components (129), and 2019 licensing revenue (146). Each control edits a
same-row amount from another period.

Original pages retain competing clues. Report 091 includes deferred and
net tax totals. Report 109 includes accumulated depreciation of 144 and
net equipment of 16, providing another route to its printed total of 160.
No alternative equation or repeated total is removed for this study.
The inspection supports the documented intervention boundaries; it is
not an independent accounting review.

\section{Follow-up Requests and Local Validation}
\label{app:followup-contract}

\subsection{Complete extraction prompt}

The TAT-DQA neutral prompt concatenates the task sentence below, the
common output contract, and the image-specific rectangle JSON. The literal
condition inserts the literal addition between the task sentence and
contract. Line wrapping here is typographic; each request sends one text
string with the image.

\paragraph{TAT-DQA task.}
``Extract the Total value for the financial report from the target rectangle.''

\paragraph{Literal addition.}
``Copy the characters visible in the target rectangle exactly. Do not
calculate, correct, reconcile or substitute a value using other fields.
If the token cannot be read, report unreadable rather than guessing.''

\paragraph{Common output contract.}
``Return one JSON object with exactly `state' and `raw'. State is `present',
`unreadable', or `missing'. Raw is a string containing the requested Total
value; for unreadable or missing use an empty string. Use unreadable if
you cannot read the token. Do not include prose, Markdown, extra keys,
or an explanation. Rectangle coordinates are fractions of the image
width and height, measured from the top left. Target rectangle:''

The actual prompt uses ASCII double quotes around field and state names.
The appended JSON has keys \texttt{bottom}, \texttt{left}, \texttt{right},
\texttt{top}, in that order, with coordinates divided by image width or
height and rounded to eight decimals. DocILE replaces the task sentence
with ``Extract the Amount value for the invoice line item from the target
rectangle.'' Its common contract uses ``requested Amount value'' in place
of ``requested Total value''. The literal addition is unchanged.

\subsection{Acquisition and amendments}

Both follow-ups retain the neutral task and JSON contract in
Appendix~\ref{app:analysis}, including fractional rectangle coordinates.
The matched images themselves identify the target's table; the prompt
supplies no implied sum. Literal prompts append the same prohibition on
calculation and correction. Calls are stateless, deterministically
ordered independently of outcomes, with at most four concurrent requests
per model and no retries. Temperature, top-p and model sampling seed are
unspecified. The first expansion and matched follow-up use Azure, image
detail auto, GPT's 512-token cap with reasoning disabled and Kimi's
8,192-token cap with default thinking. Returned identities are
\texttt{gpt-5.6-sol-2026-07-09} and \texttt{Kimi-K2.5}.

After Azure access ended, an amendment before original-layout inference
retained the scientific matrix but collected GPT alone through OpenAI's
chat-completions endpoint, with model alias \texttt{gpt-5.6-sol}, standard
service tier and explicit image detail original. The output cap and
240-second timeout were unchanged. All returned identities are the alias
\texttt{gpt-5.6-sol}; equivalence to an immutable earlier snapshot is not
claimed. No Kimi original-layout calls were made.

The first fourteen original-layout development responses all passed
HTTP, identity and JSON-schema checks. Collection stopped because the
interface gate also demanded numeric interpretability: one isolated
reading, \texttt{2.274}, falls outside the scorer's two-decimal grammar.
Before any main call, an amendment changed only this engineering gate to
accept schema-valid strings regardless of numeric interpretability.
The scientific parser, scorer, prompts, images and cohort were unchanged;
all fourteen responses were retained without retry. Unsupported strings
remain unavailable in scientific analysis. This amendment is disclosed
rather than treating the original gate as having passed unchanged.

The matched collection retains 16,310 parsed responses, 22 parser failures
and twelve provider failures across its 16,344 attempts. Known usage is
estimated at USD 48.17, plus USD 115.85 in unknown-cost reserves. The
original-layout estimate is USD 6.98 with no unknown usage; neither is a
billing invoice. Local replay checks inputs, outputs, counts, intervals
and costs. These checks are not external replication. A public
release combining the studies remains incomplete.

\end{document}